\documentclass[pdflatex,sn-standardnature]{sn-jnl}
\usepackage[a4,center,off]{crop}
\usepackage{etoolbox}
\makeatletter
\def\Titlefont{\reset@font\fontsize{15bp}{18bp}\selectfont\titraggedcenter}
\def\Authorfont{\reset@font\fontsize{10.5bp}{12.5bp}\selectfont\boldmath\titraggedcenter}
\def\addressfont{\reset@font\fontsize{9bp}{11bp}\selectfont\titraggedcenter}
\patchcmd{\ps@titlepage}{Springer Nature 2021 \LaTeX\ template}{}{}{}
\patchcmd{\ps@headings}{Springer Nature 2021 \LaTeX\ template}{}{}{}
\patchcmd{\ps@headings}{Springer Nature 2021 \LaTeX\ template}{}{}{}
\makeatother
\usepackage{braket}
\usepackage{placeins}
\usepackage{xcolor}
\theoremstyle{thmstyleone}%
\theoremstyle{thmstyletwo}%

\theoremstyle{thmstylethree}%

\begin{document}

\title{NIR OLEDs Beyond the Molecular Energy-Gap Law through Strong Light--Matter Coupling}
\author*[1,2]{Ahmed Gaber Abdelmagid}\email{ahmed.abdelmagid@uni-koeln.de}

\author[1]{Olli Siltanen}

\author[1]{Hassan Ali Qureshi}

\author*[2]{Andreas Mischok}\email{andreas.mischok@uni-koeln.de}

\author[2]{Sabina Hillebrandt}

\author*[2,3]{Malte C. Gather}\email{malte.gather@uni-koeln.de}

\author*[1]{Konstantinos S. Daskalakis}\email{konstantinos.daskalakis@utu.fi}

\affil[1]{\orgdiv{Department of Mechanical and Materials Engineering}, \orgname{University of Turku}, \city{Turku}, \postcode{20014}, \country{Finland}}

\affil[2]{\orgdiv{Humboldt Centre for Nano- and Biophotonics, Department of Chemistry and Biochemistry}, \orgname{University of Cologne}, \city{50939 Cologne}, \country{Germany}}

\affil[3]{\orgdiv{SUPA, School of Physics and Astronomy}, \orgname{University of St Andrews}, \city{St Andrews}, \postcode{KY16 9SS}, \country{UK}}

\abstract{Pushing organic molecules to emit in the near infrared (NIR) creates an unfavourable competition between photon emission and vibronically assisted non-radiative decay, known as the molecular energy-gap law. Here we report a NIR OLED architecture that circumvents this limitation through strong light--matter coupling. An efficient deep-red emitter employing thermally activated delayed fluorescence generates excitons electrically. A separate strong-coupling layer, whose absorption lies within the emission band of the emitter, forms an angle-stable lower polariton mode in the red tail of this band that is radiatively pumped by the emitter. This approach shifts the emission beyond 800~nm and halves its linewidth while retaining an external quantum efficiency above 10\,\%, to our knowledge the highest of any OLED operating in this range. We elucidate this behaviour through time-resolved photoluminescence measurements and rate-equation modelling, finding a significant enhancement of the Purcell factor for the lower polariton branch, which efficiently funnels excited states into NIR emission at all angles. Polaritonic engineering thus decouples the emission wavelength from the molecular gap that otherwise governs non-radiative loss.}

\maketitle
\thispagestyle{plain}  
\pagestyle{plain}      

\newpage

\section*{Introduction}

Near-infrared (NIR) light sources underpin a growing range of technologies, from optical communication and security authentication to biophotonic sensing, photodynamic therapy and photobiomodulation~\cite{Minotto2020,Zampetti2019_ADFM,Hong2017NIRFluorophores,Jeon2019SandwichOLEDs}. Skin-conformable biophotonics places particularly demanding requirements on the light source, namely mechanical flexibility, low thickness and large-area emission. Organic light-emitting diodes (OLEDs) combine these features naturally and are therefore attractive for wearable health monitoring and continuous optical sensing~\cite{Murawski2021_AOM}. Their adoption in the NIR, however, is held back by the molecular energy-gap law. As the optical gap of an emitter narrows, vibronically assisted non-radiative decay competes increasingly with photon emission, which lowers the efficiency and broadens the spectrum. This is particularly true for emitters employing thermally activated delayed fluorescence (TADF), because their long excited-state lifetimes and reduced oscillator strengths exacerbate the problem~\cite{dosSantos2024_MCF}.

The energy-gap law is evident in the efficiencies reported for NIR OLEDs. Whereas external quantum efficiencies (EQEs) of 20 to 30\,\% are routinely achieved in the visible, to our knowledge no OLED with peak emission beyond 800~nm has exceeded 10\,\% EQE, and devices based on TADF emitters in particular show a steep drop in EQE with increasing wavelength. Existing solutions for the NIR are chemically specific, with aggregated Pt(II) complexes showing by far the best performance beyond 800~nm~\cite{Wang2020PtPhosphors800nm,Kim2023TetradentatePtOLEDs,dosSantos2024_MCF}. For heavy-metal-free TADF emitters, which are highly successful at visible wavelengths, the best reported EQE beyond 800~nm is 2.6\,\%~\cite{Wang2023_AFM_DCNSPTPA,Li2026Beyond800nm}. Broader adoption of NIR OLEDs therefore calls for strategies that lift the burden of designing emitters that are simultaneously low-gap, efficient, spectrally pure and stable---a set of requirements that molecular design alone struggles to satisfy~\cite{Zampetti2019_ADFM,Minotto2021_LSA,dosSantos2024_MCF,Ahadzadeh2025_AFM,Li2026Beyond800nm}.

Engineering organic optoelectronic devices to sustain polariton modes has recently emerged as a promising route to relax molecular design constraints. Polaritons are hybrid light--matter states that form when molecular excitons couple strongly to confined cavity photons. Owing to their photonic component, polaritons allow otherwise localized molecular excitations to acquire properties such as spatial delocalization and low effective mass, and a suitably designed optical mode can enhance their radiative decay rates. These modified properties have enabled enhanced exciton diffusion, long-range energy transport and suppressed exciton--exciton annihilation~\cite{Coles2014PolaritonMediatedEnergyTransfer,Xiang2020IntermolecularVibrationalEnergyTransfer,Balasubrahmaniyam2023EnhancedDiffusionBallisticMotion}. For many years, however, this promise remained largely confined to optically excited proof-of-concept systems, and only recently have polaritons begun to move from fundamental demonstrations into high-performance organic optoelectronics. Polariton-enhanced radiative decay has been shown to extend the operational lifetime of blue phosphorescent OLEDs by lowering the exciton density and suppressing exciton-induced degradation pathways~\cite{Zhao2024StableBluePHOLEDsPurcell,Zhao2025DeepBlueTandemPHOLEDsPurcell}. We have recently shown that, in the visible, dispersion engineering of polariton modes can yield efficient OLEDs with narrowband and angle-independent emission spectra~\cite{Mischok2023_NatPhoton,mischok2025narrowband,Witt2024_ACSPhoton}. In organic photodetectors, polaritons have extended and enhanced the spectral response beyond the bare molecular absorption~\cite{Eizner2018_ACSPhoton} and enabled spectrally narrow, angle-independent NIR detection with high responsivity~\cite{Abdelmagid2025_AOM}. The equivalent step for emission, efficient polariton-mediated electroluminescence (EL) beyond the intrinsic spectrum of a molecular emitter, has not been attempted.

\begin{figure}[h]%
\centering
\includegraphics[width=1\textwidth]{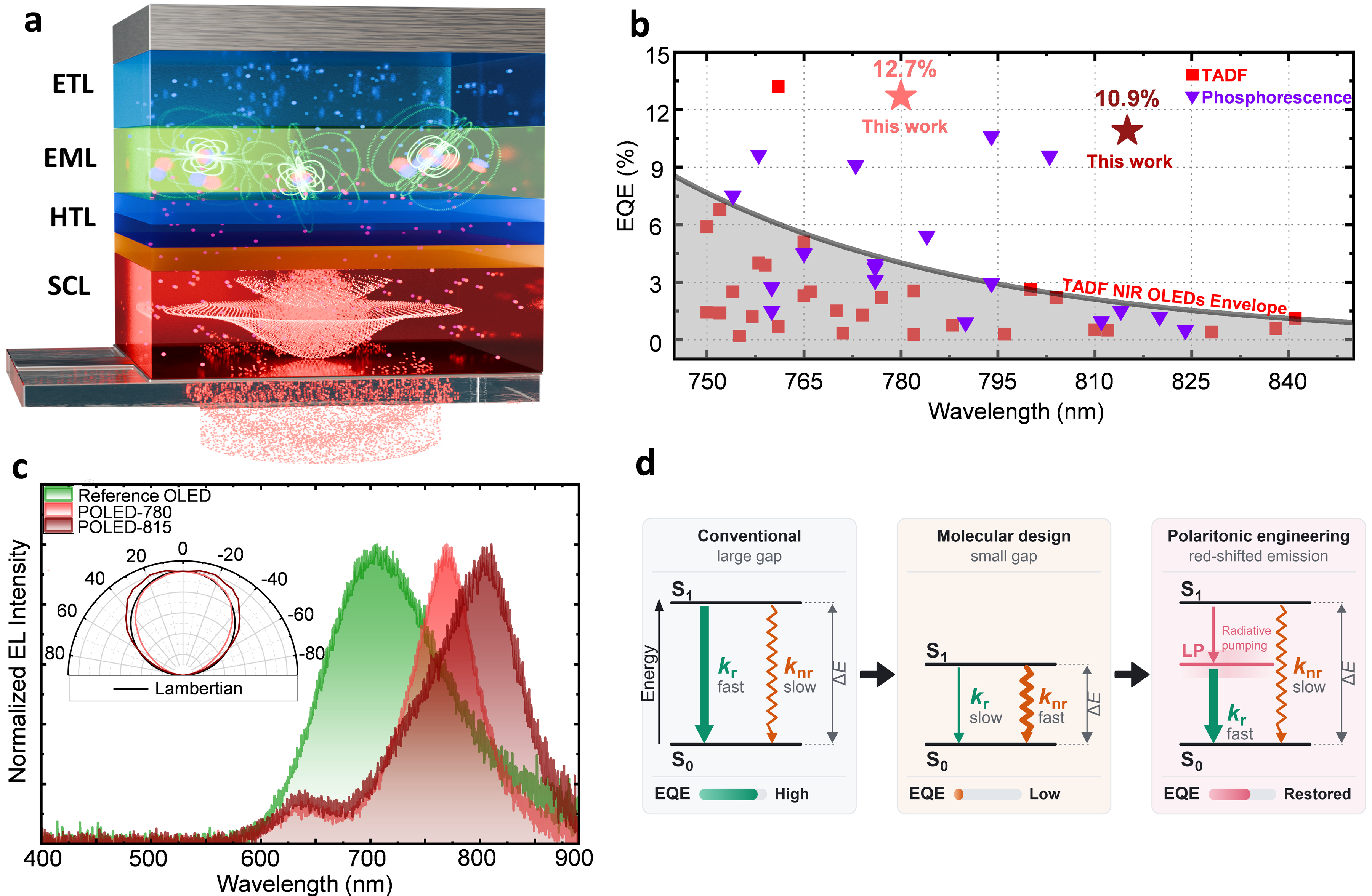}
\caption{
Concept and performance benchmarking of polariton OLEDs (POLEDs) emitting in the NIR.
(a) Schematic device architecture, in which an emissive layer (EML) is combined with a strong-coupling layer (SCL) inside the optical cavity formed by the two metal electrodes to form polaritonic emitting states in the NIR.
(b) Peak EQE versus peak electroluminescence wavelength for literature-reported TADF (squares) and phosphorescent metal-complex (triangles) NIR OLEDs between 750 and 850~nm, together with the two devices of this work (stars). The grey line and shading mark the envelope of the reported TADF data.
(c) Normalized electroluminescence spectra of a reference OLED without SCL and of two POLEDs tuned to different peak wavelengths (POLED-780 and POLED-815). Inset: angular emission profiles compared with an ideal Lambertian emitter.
(d) Conceptual comparison of two routes from conventional emission at a large optical gap (left) to NIR emission. Decreasing the electronic gap through molecular design increases non-radiative decay exponentially (centre). In the polaritonic design, the molecular gap is unchanged and red-shifted emission arises from radiative pumping of lower polariton (LP) states without increasing internal losses (right).
}
\label{Fig1}
\end{figure}

Here we show that strong light--matter coupling can shift the emission spectrum of an efficient deep-red TADF emitter into the NIR without changing its molecular gap (Fig.~\ref{Fig1}a). Electrical exciton generation takes place in an optimized emissive layer (EML) based on the TADF emitter DCN-SPTPA, which in a conventional OLED stack emits at 716~nm~\cite{Wang2023_AFM_DCNSPTPA}. A separate strong-coupling layer (SCL) based on the molecular absorber SubNc, placed with the EML between the two metal electrodes that form a first-order optical cavity, sustains a lower polariton (LP) mode that is radiatively pumped by the EML. Tuning the cavity for emission at 780 and 815~nm yields polariton OLEDs (POLEDs) with peak EQEs of 12.7 and 10.9\,\%, respectively. Both values lie above the trend expected for TADF emitters constrained by the energy-gap law, and the latter, to our knowledge, exceeds the best EQE reported for any OLED with peak emission beyond 800~nm (Fig.~\ref{Fig1}b, Supplementary Tables~\ref{tab:literature_eqe} and \ref{tab:phosphorescent_literature_eqe}). Emission through the polariton mode narrows the linewidth to as little as 65~nm, half that of the intrinsic DCN-SPTPA spectrum (Fig.~\ref{Fig1}c). Under pulsed driving, the POLEDs generate an optical power density of up to 10$^{5}$~mW\,m$^{-2}$, to our knowledge the highest reported for TADF-based NIR OLEDs opening a route to efficient, narrowband NIR OLEDs for wearable photonics and skin-conformable spectroscopy.

In contrast to earlier work on SCL-based POLEDs, the absorption band of the SCL used here reaches well into the intrinsic emission spectrum of the EML rather than being mostly on its high-energy side. This allows a substantial red shift of the LP mode with respect to the intrinsic emission peak of DCN-SPTPA across all angles. As a result, our POLEDs show near-Lambertian emission and a largely angle-independent spectrum, distinguishing their output from the passive spectral filtering observed in a weakly coupled microcavity OLED, whose emission blue-shifts towards the intrinsic DCN-SPTPA peak at larger angles.

Time-resolved photoluminescence, optical simulations and a rate-equation model support our picture of the EML acting as an electrically driven exciton reservoir that radiatively pumps the LP mode. Importantly, while reducing the molecular energy gap typically accelerates non-radiative decay, our model quantitatively reproduces the kinetics of the red-shifted polariton emission without assuming additional non-radiative losses (Fig.~\ref{Fig1}d). Angle- and wavelength-resolved calculations of the Purcell factor further show a strong enhancement of emission along the lower polariton branch, by up to a factor of seven, while the Purcell factor near the intrinsic emission peak of DCN-SPTPA remains around one at all angles. These findings provide a mechanistic basis for the high device efficiency: the emission energy is shifted by engineering a hybrid optical state, while the radiative channel is strengthened rather than compromised.

\section*{Results}
The general architecture of the NIR POLED is shown in Fig.~\ref{Fig1}a. Charge recombination occurs in an optimized EML, consisting of 20~nm of 20~wt\% DCN-SPTPA dispersed in a CBP matrix. DCN-SPTPA is a recently developed TADF emitter that has shown stable OLED operation with an EQE of up to 24\,\% at 716~nm~\cite{Wang2023_AFM_DCNSPTPA}. The SCL consists of SubNc:TAPC:F$_6$TCNNQ in a 48:48:4~wt\% ratio, with the excitonic resonances of SubNc facilitating strong coupling and the F$_6$TCNNQ-doped TAPC matrix providing efficient hole transport through the SCL. The absorption band of the SCL extends well into the emission spectrum of the EML (Supplementary Fig.~\ref{S2}). The full device stack is described in the Methods.

Figure~\ref{Fig1}c compares the EL spectra and angular emission profiles of two POLEDs with an uncoupled reference OLED based on the same EML composition. The POLEDs differ in optical thickness and show red-shifted, narrowed emission peaking at 780~nm (linewidth $\sim$65~nm, POLED-780) and 815~nm (linewidth $\sim$95~nm, POLED-815), compared with $\sim$130~nm linewidth for the uncoupled EML reference. A weak high-energy shoulder near 650~nm is observed in the polariton EL spectra and is assigned to residual emission from the middle polariton branch, which is resolved more clearly in the angle-resolved measurements discussed below. The inset of Fig.~\ref{Fig1}c shows that both POLEDs retain near-Lambertian angular emission profiles, similar to that of the reference OLED without cavity (Supplementary Note~\ref{Lambertian_calc}).

\begin{figure}[b]%
\centering
\includegraphics[width=1\linewidth]{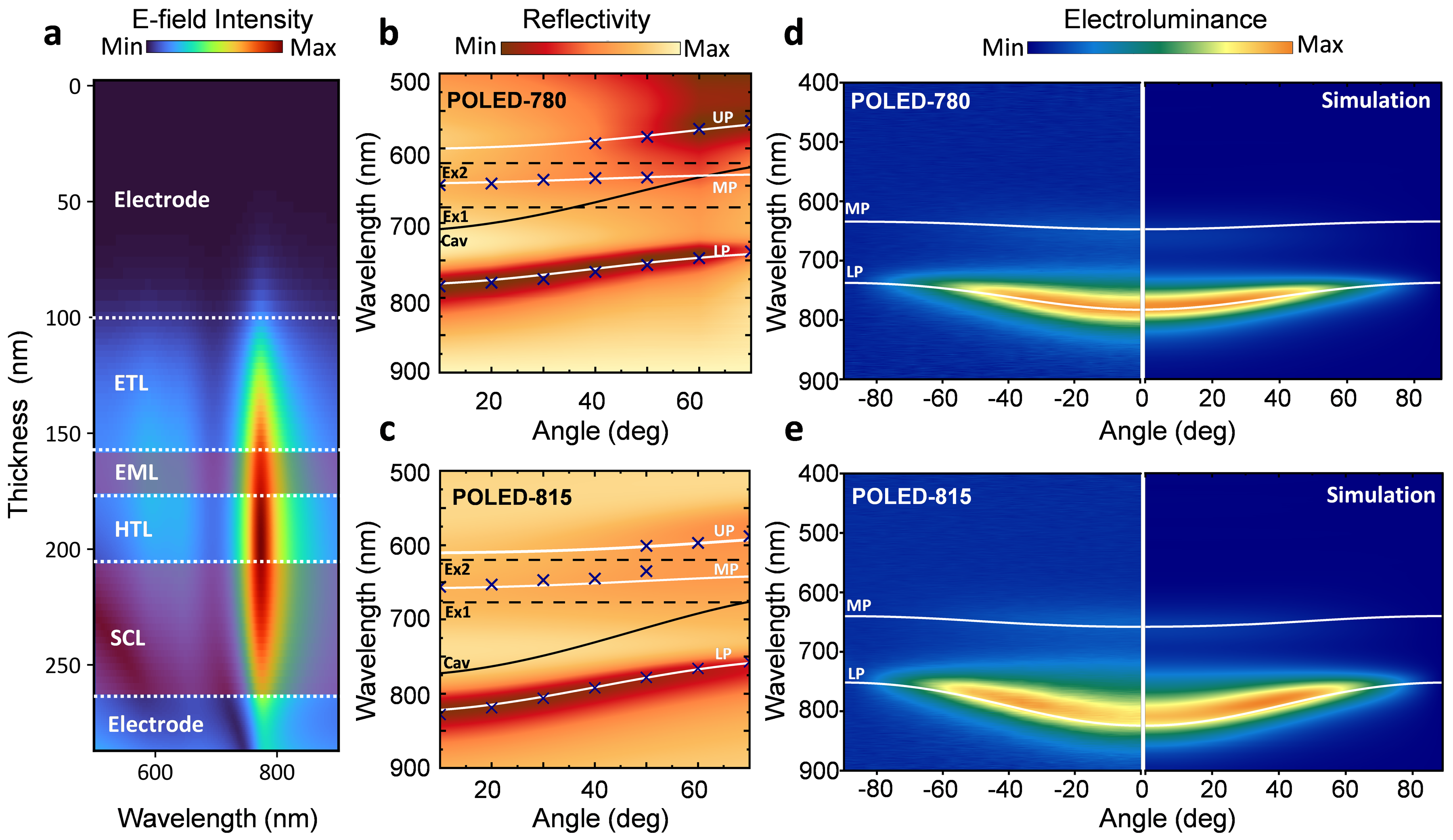}
\caption{
Optical design and angle-resolved characterization of the NIR POLEDs.
(a) Simulated electric-field intensity distribution across the POLED-780 stack.
(b, c) Angle-resolved reflectivity of POLED-780 (b) and POLED-815 (c). False-colour maps, transfer-matrix-method (TMM) simulations; blue crosses, experimentally extracted reflectivity minima; white solid lines, CHO fits to the UP, MP and LP branches; black dashed lines, SubNc exciton resonances (Ex); black solid line, uncoupled cavity mode (Cav).
(d, e) Measured (left) and simulated (right) angle-resolved EL maps of POLED-780 (d) and POLED-815 (e), with the CHO fits of the MP and LP branches.
}
\label{Fig2}
\end{figure}

The calculated electric-field-intensity distribution across the POLED-780 stack is presented in Fig.~\ref{Fig2}a. The field is confined between the metallic electrodes and reaches a maximum at 780~nm in the centre of the organic cavity. This highlights a practical advantage of NIR POLEDs: previous POLEDs emitting in the visible~\cite{Mischok2023_NatPhoton,mischok2025narrowband} used second-order cavity designs, which require careful positioning of the EML and SCL to ensure each overlaps with a different antinode of the cavity. By contrast, the electric field of the longer-wavelength NIR mode has a spatial distribution that is broad enough to cover the EML and SCL simultaneously within a first-order cavity. This allows for a simpler device architecture while still ensuring that electrical excitation and polariton formation are spatially separated but optically coupled.

We next verified strong light--matter coupling in the POLEDs using angle-resolved reflectivity data. Figure~\ref{Fig2}b,c compares transfer-matrix-method (TMM) reflectivity simulations for the two POLEDs (false colour map) to the reflectivity minima extracted from experimental data (crosses). For POLED-780, the upper polariton (UP), middle polariton (MP) and lower polariton (LP) branches are resolved over the measured angular range and display the characteristic anti-crossing around the two SubNc exciton energies (1.82 and 2.0~eV). For the more red-detuned POLED-815, the LP branch remains visible and shows the expected anti-crossing, whereas the UP branch is only partly captured because of its reduced optical contrast.

A coupled-harmonic-oscillator (CHO) model reproduces the measured mode positions (solid lines in Fig.~\ref{Fig2}b,c). The fit for POLED-780 yields vacuum Rabi splittings of $\hbar\Omega_\mathrm{R}=340$ and 220~meV for the Ex1 and Ex2 resonances, respectively, and Hopfield coefficients that put the excitonic fraction of the LP at normal incidence at 38\,\%. Because the 1.82~eV SubNc resonance lies within the emission band of DCN-SPTPA, the LP at normal incidence (1.59~eV, 780~nm) is placed in the red tail of the EML emission (Supplementary Fig.~\ref{S2}). The extracted splittings satisfy the strong-coupling criterion $\hbar\Omega_\mathrm{R} > \tfrac{1}{2}\left(\gamma_\mathrm{cav}+\gamma_\mathrm{ex}\right)$, where $\gamma_\mathrm{cav} \leq 164$~meV is the cavity linewidth and $\gamma_\mathrm{ex} = 151$ and 230~meV are the linewidths of the Ex1 and Ex2 transitions, respectively, consistent with the observed anti-crossing arising from strong coupling. TMM simulations of the corresponding cavity without the SubNc exciton contribution show only the uncoupled cavity mode (Supplementary Fig.~\ref{CavTMM}), further corroborating that the anti-crossing arises from exciton--photon hybridization in the SCL.

Figure~\ref{Fig2}d,e shows the angle-resolved EL of the two POLEDs together with the corresponding source-dipole TMM simulations. In both devices, the measured EL follows the LP dispersion, providing direct evidence that the emission occurs through the polariton mode. For the less red-detuned POLED-780, the EL maximum is distributed nearly uniformly from the LP band bottom to angles of approximately 45$^\circ$. In contrast, for the more red-detuned POLED-815, the emission maximum shifts slightly away from the band bottom and towards higher angles. In both cases, however, the flattened dispersion of the LP keeps the POLED emission in the tail of the EML spectrum at all angles; the emission extends beyond 60$^\circ$ and remains close to Lambertian (Supplementary Note~\ref{Lambertian_calc}). In a weakly coupled microcavity OLED (MC OLED) with the same EML but without SubNc, the cavity mode and emission blue-shift towards the EML emission band as the observation angle increases, and the angular profile deviates substantially from Lambertian, consistent with passive spectral filtering (Supplementary Figs.~\ref{S1} and \ref{S3}).

The simulated EL maps reproduce the measured spectral position, angular evolution, and relative intensity distribution of the emission (Fig.~\ref{Fig2}d,e). This agreement shows that the angular redistribution can be explained by the detuning-dependent overlap between the EML emission and the optical density of states of the LP without invoking changes in electrical recombination. It supports a radiative-pumping picture in which the EML acts as an internal emitter that feeds the LP mode. Additional polariton-mediated relaxation pathways may still be present, but they are not required to account for the observed steady-state EL~\cite{Abdelmagid2024}.

\begin{figure}[h]%
\centering
\includegraphics[width=1\linewidth]{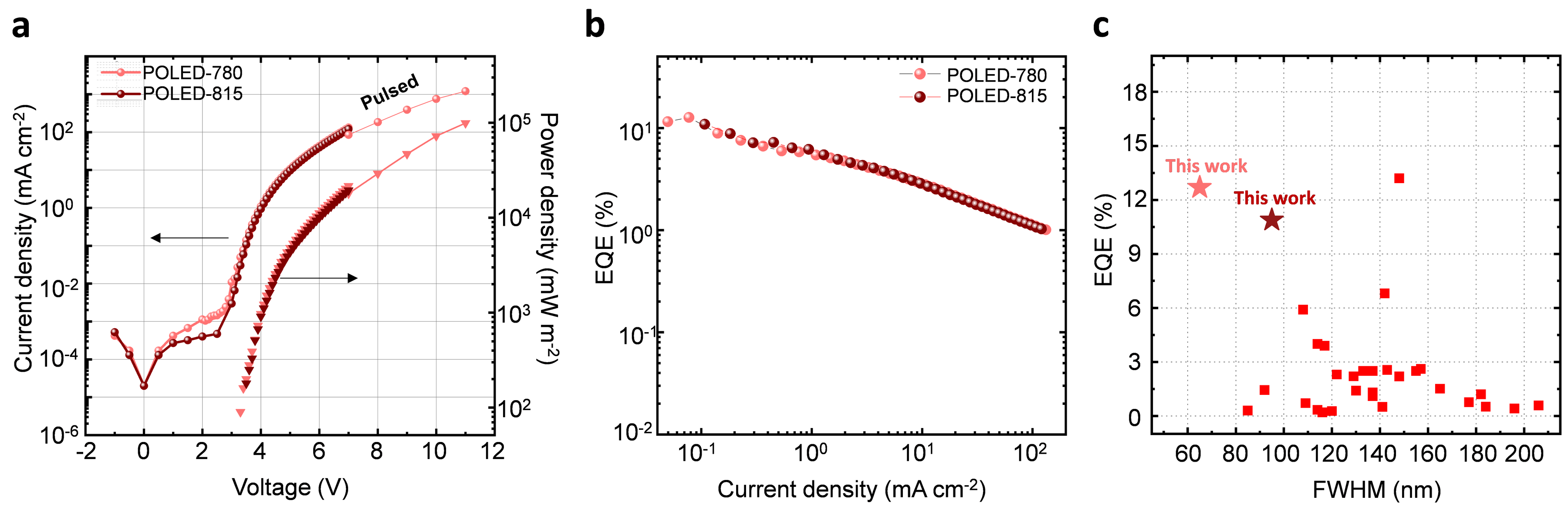}
\caption{
Electrical characteristics and spectral-performance benchmarking of NIR POLEDs. 
(a) Current-density--voltage characteristics (circles, left axis) and optical power density (triangles, right axis) of POLED-780 and POLED-815; the data for POLED-780 above 7~V were recorded under pulsed driving.
(b) EQE as a function of current density for both devices.
(c) Peak EQE versus EL full width at half maximum (FWHM) for reported TADF NIR OLEDs with peak emission between 750 and 850~nm (Supplementary Tables~\ref{tab:literature_eqe}), together with the two devices of this work. The FWHM values of the literature TADF OLEDs were estimated by digitizing the published electroluminescence spectra in the corresponding references.
}
\label{Fig3}
\end{figure}

Figure~\ref{Fig3} summarizes the electrical characteristics of the POLEDs. The current-density--voltage characteristics confirm efficient diode operation, with low leakage current under reverse bias and well-defined turn-on behaviour at forward bias (Fig.~\ref{Fig3}a). POLED-815 requires a slightly higher operating voltage than POLED-780, consistent with the thicker optical cavity required to red-shift the LP emission further.

POLED-780 and POLED-815 both show high EQEs at low current density, peaking at 12.7 and 10.9\,\%, respectively, followed by an efficiency roll-off with increasing current density (Fig.~\ref{Fig3}b). The two devices exhibit nearly identical roll-off behaviour, indicating that shifting the polariton emission further into the NIR does not introduce an electrical performance penalty. This comparison is particularly relevant for DCN-SPTPA, whose emission wavelength and efficiency are strongly concentration-dependent~\cite{Wang2023_AFM_DCNSPTPA}. Although OLEDs using a host-free, undiluted EML of DCN-SPTPA also emit near 800~nm, their EQE is limited to 2.61\,\%~\cite{Wang2023_AFM_DCNSPTPA}, showing that molecular red-shifting through aggregation severely reduces efficiency. By contrast, the polaritonic architecture reaches comparable wavelengths with a four- to five-fold higher EQE. Measurements across nominally identical pixels show narrow EQE distributions centred at $10.5 \pm 1.6$\,\% for POLED-780 and $9.3 \pm 0.9$\,\% for POLED-815, confirming that the peak EQEs quoted above are not isolated values (Supplementary Table~\ref{tab:statistics}).

POLED-780 was also tested under pulsed driving, which gives access to substantially higher current and optical power densities and confirms that the architecture remains electrically robust under high-injection conditions. At a driving voltage of 11~V, the device reaches current densities above 1~A\,cm$^{-2}$ and an optical power density of 10$^{5}$~mW\,m$^{-2}$, a value that, to our knowledge, has not been exceeded by any TADF-based NIR OLED.

As discussed above, another consequence of low-gap molecular emission can be a loss of spectral purity. Figure~\ref{Fig3}c benchmarks this trade-off by comparing the full width at half maximum (FWHM) of the EL spectrum to the peak EQE for reported high-performance NIR OLEDs in the 750--850~nm range. Most devices in this spectral window show linewidths above 100~nm and EQEs below 10\,\%, and the only TADF device with a higher EQE than POLED-780 in this range (13.2\,\% at 761~nm~\cite{Tai2023_CEJ_139534}) has a linewidth of about 150~nm. The POLEDs reported here combine EQEs above 10\,\% with linewidths of $65$--95~nm.

\begin{figure}[t!]
\centering
\includegraphics[width=1\textwidth]{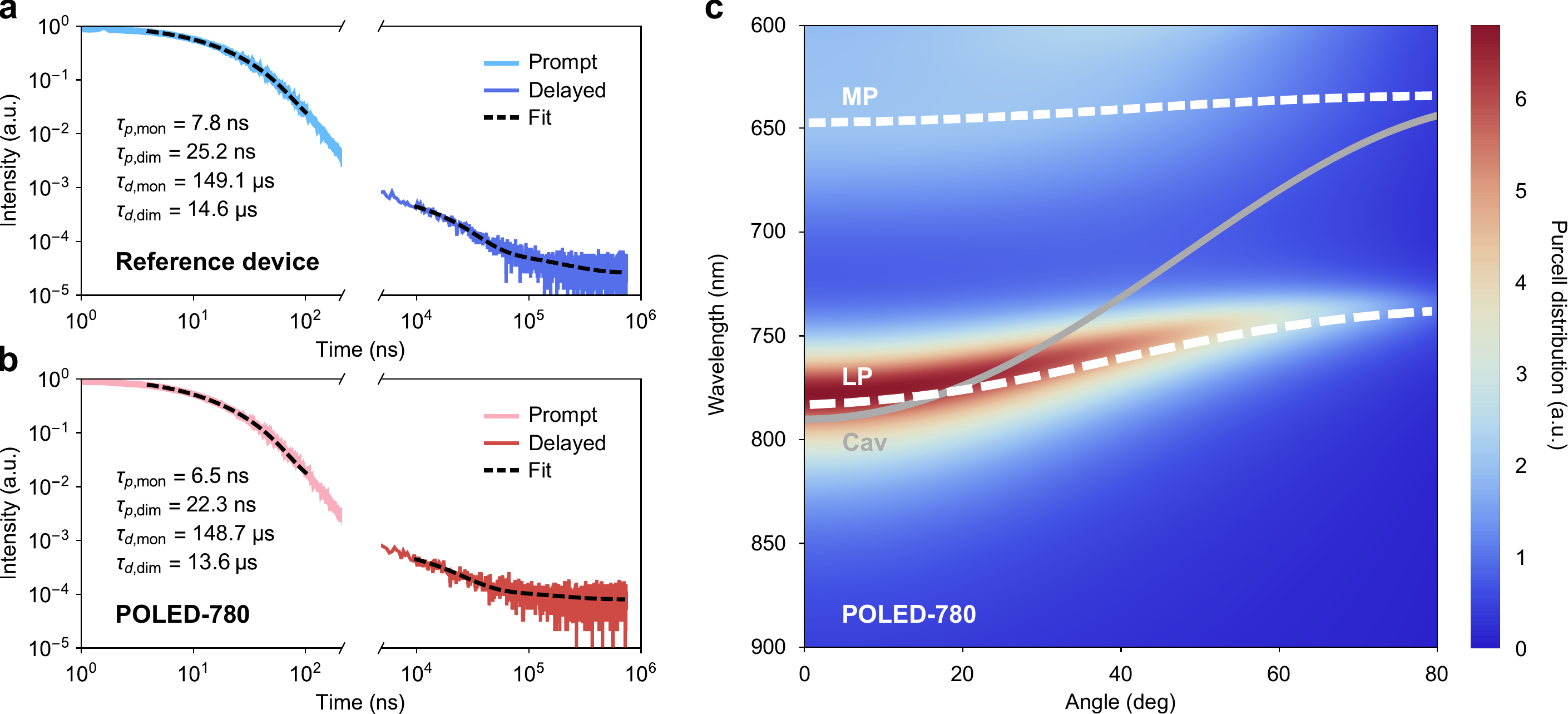}
\caption{
Emission kinetics and Purcell enhancement. 
(a) Prompt (light blue) and delayed (dark blue) emission from the reference OLED.
(b) Prompt (light red) and delayed (dark red) emission from POLED-780. Black dashed lines in (a) and (b) are fits with four lifetimes (prompt/delayed, monomer/dimer), as given in the panels. Polaritonic engineering mainly reduces the prompt lifetimes $\tau_{p,\text{mon}}$ and $\tau_{p,\text{dim}}$, consistent with Purcell-enhanced radiative pumping.
(c) Angle- and wavelength-dependent Purcell distribution for POLED-780 from TMM source-dipole simulations; white dashed lines are the CHO fits of the MP and LP branches. The grey solid line shows the uncoupled cavity mode of the MC OLED, tuned to approximately the same wavelength at normal incidence.
}
\label{Fig4}
\end{figure}

To understand how the high EQE is preserved as the emission is shifted into the NIR, we investigated the emission kinetics using time-resolved photoluminescence (TRPL) measurements. The reference OLED and POLED-780 show both prompt and delayed components characteristic of the TADF emission of DCN-SPTPA (Fig.~\ref{Fig4}a,b). The decays are well described by prompt and delayed contributions from monomer-like and dimer-like DCN-SPTPA species (with lifetimes, $\tau_{p,\mathrm{mon}}$, $\tau_{d,\mathrm{mon}}$, $\tau_{p,\mathrm{dim}}$ and $\tau_{d,\mathrm{dim}}$), consistent with the high emitter concentration used in the EML~\cite{Wang2023_AFM_DCNSPTPA}. Compared to the monomer emission, the dimer shows a longer prompt lifetime but a shorter delayed lifetime, which can be attributed to the reduced oscillator strength and singlet--triplet energy gap, respectively~\cite{Wang2023_AFM_DCNSPTPA}.

The polariton device shows faster prompt emission than the reference OLED: the monomer-like lifetime decreases from $\tau_{p,\mathrm{mon}}=7.8$~ns to $6.5$~ns, while the dimer-like lifetime decreases from $\tau_{p,\mathrm{dim}}=25.2$~ns to $22.3$~ns. In contrast, the delayed components remain nearly unchanged, with $\tau_{d,\mathrm{mon}}\approx149$~\textmu s in both devices and $\tau_{d,\mathrm{dim}}$ changing only slightly from $14.6$~\textmu s to $13.6$~\textmu s. A reduction of the prompt lifetime relative to the corresponding reference is also observed for the weakly coupled MC OLED (Supplementary Fig.~\ref{S5}), indicating that the acceleration arises from the modified optical environment in both cases. As shown below, the two devices differ in where this enhancement occurs.

We calculated the radiative enhancement expected from the optical environment using source-dipole TMM simulations. Figure~\ref{Fig4}c shows the angle- and wavelength-dependent Purcell distribution of POLED-780, together with the CHO fits of the MP and LP branches. The strongest enhancement follows the LP branch and overlaps the red tail of the EML emission, reaching a factor of seven at the band bottom, whereas the Purcell factor near the intrinsic emission peak of DCN-SPTPA remains close to unity. For the weakly coupled MC OLED, the enhancement instead follows the cavity mode, which disperses from about 790~nm at normal incidence to 650~nm at 80$^\circ$ and crosses the EML emission peak at around 45$^\circ$, where its Purcell factor is largest (Supplementary Fig.~\ref{S5}c). The MC OLED therefore favours the intrinsic emission at oblique angles, whereas in the POLED the enhancement remains confined to the red tail of the EML spectrum at all angles, in line with the angle-resolved EL in Fig.~\ref{Fig2}d,e and Supplementary Fig.~\ref{S3}. 

We used the Purcell distribution in Fig.~\ref{Fig4}c as an input to a heuristic rate-equation model for the prompt and delayed emission dynamics of DCN-SPTPA (Supplementary Note~\ref{rate_equation}). Without introducing additional polariton-specific population-transfer channels, the model reproduces the experimentally extracted prompt lifetimes, giving $\tau_{p,\mathrm{mon}}=7.6$~ns for the reference OLED and $6.2$~ns for the POLED, in good agreement with the measured values of $7.8$~ns and $6.5$~ns. This further supports a radiative-pumping picture in which the EML emission couples into the LP mode.

This interpretation is also supported by an analytical treatment in a regime where the lower polariton depopulates faster than the EML exciton dynamics (Supplementary Note~\ref{pumping}). Here, the polariton mode can be adiabatically eliminated and the emission rate reduces to a Purcell-type radiative-pumping rate~\cite{perez2025radiative,Qureshi2025,Siltanen2026}. Thus, although the optical mode is strongly coupled, the EML interacts with it in a cavity-like manner: the lower polariton replaces the bare cavity resonance as the radiative channel. The same picture accounts for the angle-resolved emission and for the dependence of the EQE on polariton detuning. When the LP mode is tuned further away from the EML emission, the spectral overlap is reduced, and the model predicts less efficient radiative pumping (Supplementary Note~\ref{pumping}). This trend is consistent with the experiments: the more red-detuned device shows weaker population of the LP branch in the angle-resolved EL maps (Fig.~\ref{Fig2}d,e) and a correspondingly lower EQE (Fig.~\ref{Fig3}). To estimate how far the LP can be tuned to the red before this becomes limiting, we used the same model to calculate the fraction of EML excitons that radiatively pump the LP (Supplementary Note~\ref{EUE}). For the present architecture, this fraction falls to half of its maximum when the LP is tuned to 900~nm at normal incidence, and to about 10\,\% at 950~nm (Supplementary Fig.~\ref{S7}). The EQE can be expected to follow a similar trend.

\section*{Discussion}

We have demonstrated a NIR OLED architecture that uses microcavity polaritons to achieve high-efficiency, spectrally narrowed electroluminescence in a wavelength range where organic emitters are strongly constrained by the molecular energy-gap law. By combining an efficient DCN-SPTPA EML with a separate SubNc-based SCL, the device separates electrical exciton generation from polariton formation. This separation allows the OLED to retain efficient charge recombination and exciton formation in the EML, while the lower polariton provides a tunable radiative channel that shifts the emission further into the NIR. Devices emitting at 780 and 815~nm reach EQEs of 12.7 and 10.9\,\%, above the trend set by TADF emitters constrained by the energy-gap law. The electroluminescence remains spectrally narrow, with linewidths of 65--95~nm, and retains a near-Lambertian angular profile and a small spectral shift with angle.

The polaritonic route to NIR emission suffers a much smaller EQE penalty than the molecular route, but some loss remains. In a conventional stack, the same 20~wt\% DCN-SPTPA EML reaches an EQE of 24\,\% with a peak emission wavelength of 716~nm~\cite{Wang2023_AFM_DCNSPTPA}. Shifting the emission peak to 780 and 815~nm by strong coupling reduces this by about a factor of two, whereas red-shifting the same emitter to 800~nm by aggregation in a neat film reduces it by a factor of nine, to 2.6\,\%~\cite{Wang2023_AFM_DCNSPTPA}. The remaining loss in the POLEDs has several plausible contributions: the part of the EML emission that falls outside the Purcell-enhanced window of the LP is emitted weakly or not outcoupled; the thin Ag anode that forms the cavity replaces the ITO anode of the conventional stack and adds absorption; and the SCL absorbs the high-energy part of the EML emission, which contributes to the output only to the extent that it is re-emitted through the LP.

Beyond the device performance, our measurements provide a physical picture for why high EQE is retained as emission is shifted into the NIR. Time-resolved photoluminescence shows accelerated prompt emission from the polariton device, while the delayed TADF dynamics remain largely unchanged. Source-dipole transfer-matrix simulations and rate-equation modelling reproduce this acceleration as Purcell-enhanced radiative pumping from the EML into the lower polariton mode, without requiring additional non-radiative loss channels. The comparison with a weakly coupled microcavity OLED shows how Purcell enhancement follows the uncoupled cavity mode into the intrinsic emission band at oblique angles, whereas the flattened dispersion of the LP keeps the enhancement in the red tail of the EML emission at all angles. An analytical treatment further shows that, although the optical mode is strongly coupled, radiative pumping into the lower polariton retains a Purcell-like description. This provides a compact framework for future device design, in which the energy-gap-law penalty is mitigated by engineering the radiative optical channel rather than relying solely on further molecular red-shifting~\cite{perez2025radiative}.

Together, these results show that polaritonic engineering can partially decouple the emission wavelength from the non-radiative decay rate of the molecular emitter. This establishes strong light--matter coupling not only as a tool for modifying excited-state physics, but also as a pragmatic device-engineering strategy for organic optoelectronics in the NIR. By controlling wavelength, linewidth, angular profile and radiative rate through the optical mode, this platform offers a design strategy for efficient, narrowband and angle-stable NIR OLEDs. Such devices could support NIR photonic applications that require low-cost fabrication, large-area emission and compatibility with flexible substrates. More broadly, the work suggests that future progress in NIR organic emitters need not rely on molecular synthesis alone, but can be accelerated by co-designing the emitter, the optical cavity and the polaritonic radiative channel.

\section*{Methods}\label{sec11}

\subsection*{Device fabrication}
The studied OLEDs were deposited by thermal evaporation of organic and metal thin films onto cleaned glass substrates under high vacuum (\({\sim}10^{-7}\,\mathrm{mbar}\)). Before fabrication, substrates were cleaned by ultrasonication in acetone, isopropyl alcohol, and deionised water (10 min each), followed by UV–ozone treatment for 3 min. The layer sequence (thickness in nm) was: Ag (20; semi‐transparent bottom contact/mirror) / MoO\(_x\) (1) / TAPC:SubNc:F$_6$TCNNQ (x; 48:48:4 \%) / TAPC (10) / TCTA (10) / mCP (10) / DCN-SPTPA:CBP (20; 20\,wt\% DCN-SPTPA in CBP, emissive layer) / TmPyPB (55) / LiF (1) / Al (100; top electrode). The SCL consists of a p-doped ternary blend of TAPC:SubNc:F$_6$TCNNQ with a thickness \(x\) chosen to set the cavity detuning (POLED-780 and POLED-815 used \(x=60\,\mathrm{nm}\) and \(70\,\mathrm{nm}\), respectively). Thicknesses were monitored in situ by calibrated quartz crystal microbalances. For optical comparison of the EML-only and EML+SCL structures, control samples were fabricated using the same organic layer sequence as the full OLEDs, but without the semi-transparent top electrode. After deposition, OLEDs were encapsulated in nitrogen with a glass lid using UV-curable epoxy (Norland NOA68) to prevent intermittent exposure to ambient air. The active area of each OLED pixel was \(4.0\,\mathrm{mm}^2\). 

\subsection*{Characterization and analysis}
Angle-resolved reflectivity spectra were recorded on an automated UV–VIS–NIR spectrophotometer (Agilent Cary 6000i with UMA). Polariton dispersions were analysed with a coupled-oscillator model to extract the UP/MP/LP branches and Rabi splittings. Current density and luminance–voltage characteristics were measured using a source-measure unit (Keithley 2450) and a calibrated amplified Si photodiode (Thorlabs PDA100A) positioned at a fixed distance of 16.7 cm; the photodiode output was read with a digital multimeter (Keithley 2100). Angle-resolved emission spectra were acquired on an in-house goniometer equipped with a fibre-coupled spectrometer (Ocean Optics HDX VIS–NIR). The EQE was obtained by combining the calibrated radiant intensity at normal incidence with the measured angular emission pattern, i.e., integrating the spectrally resolved radiant intensity over angle to account for the emission characteristics of each OLED. 

\subsection*{TRPL measurement and emission kinetics}

Time-resolved photoluminescence measurements were performed using a time-correlated single-photon counting setup. The samples were excited from the front side at an incidence angle of $40^\circ$ using 250-fs pulses at 520~nm and a repetition rate of 200~kHz, generated by a Light Conversion Pharos laser system coupled to Orpheus and Lyra modules. The emitted photoluminescence was collected with a Nikon microscope objective with a numerical aperture of 0.20 and directed to a spectrometer equipped with a 1200~grooves~mm$^{-1}$ grating. The spectrally resolved emission was detected using a PicoQuant TimeHarp 260 TCSPC module, providing an overall temporal resolution of approximately 200~ps.

Fitting multiple exponentials with a nonlinear least-squares method, we found the four-exponential model
\begin{equation}
    I(t)=\sum_{\substack{i=p,d \\ j=\text{mon,dim}}}w_{i,j}e^{-t/\tau_{i,j}}
    \label{eq:TRPL_model}
\end{equation}
to best explain the PL decay of all devices, i.e., POLED (main text), MC OLED (Supplementary Information), and the corresponding reference devices. In Eq.~\eqref{eq:TRPL_model}, $p$ denotes prompt and $d$ delayed emission, and ``mon" and ``dim" stand for ``monomer" and ``dimer", respectively. More information is provided in Supplementary Note~\ref{rate_equation}.

\section*{Funding Statement}
This project has received funding from the Research Council of Finland project “X-SHIELD” (Decision number 369819), the European Research Council (ERC) under the European Union’s Horizon 2020 research and innovation programme (grant agreement No. [948260]) and under the European Union’s Horizon Europe Framework Programme (ERC Advanced Grant agreement No. 101097878, HyAngle). M.C.G. acknowledges support from the Alexander von Humboldt Foundation (Humboldt Professorship). A.G.A. was supported by the Swedish Academy of Technical Sciences in Finland, the Walter Ahlström Foundation, the Finnish Academy for Science and Letters, and the Turku University Foundation.
 O.~S. was funded by the Research Council of Finland under PROFI 7 -- Strengthening the Profiling of Universities, on Sustainable Materials and Manufacturing (“SUSMAT”, decision number 352727). H.~A.~Q. received funding from the Finnish Cultural Foundation and the Magnus Ehrnrooth Foundation.

\section*{Author contributions}
A.G.A. and K.S.D. initiated the study and, together with A.M. and M.C.G., planned the experiments. A.G.A. designed and fabricated the devices, performed the measurements, and analyzed the data. H.A.Q. and A.G.A. performed the TRPL measurements. O.S. performed the TRPL fittings, developed the rate-equation model, and ran the Purcell simulations. S.H. contributed to OLED characterisation and data analysis. A.M. oversaw the experiments and data analysis. M.C.G. and K.S.D. provided laboratory resources and overall project supervision. All authors discussed the results. All authors contributed to the draft, discussion, and analysis of the data.

\section*{Acknowledgments}
We thank Santeri Kanerva for assistance with the preparation of Fig.~1a.

\bibliography{sn-bibliography}

\newpage
\setcounter{equation}{0}
\setcounter{figure}{0}
\setcounter{table}{0}
\setcounter{page}{1}
\newcounter{suppnote}
\newcommand{\suppnote}[2]{%
  \refstepcounter{suppnote}%
  \subsection*{Supplementary Note \thesuppnote: #1}%
  \label{#2}%
}
\makeatletter
\renewcommand{\theequation}{S\arabic{equation}}
\renewcommand{\thefigure}{S\arabic{figure}}

\begin{center}
\textbf{\Large Supplementary Information}
\end{center}
\vspace{10pt}
\begin{center}
\textbf{\Large{NIR OLEDs Beyond the Molecular Energy-Gap Law through Strong Light--Matter Coupling}}
\end{center}
\vspace{10pt}
\begin{center}
Ahmed Gaber Abdelmagid, Olli Siltanen, Hassan Qureshi, Andreas Mischok, Sabina Hillebrandt, Malte C. Gather, and Konstantinos S. Daskalakis
\end{center}

\section*{Contents}

\begin{figure}[t!]
\centering
\includegraphics[width=0.55\textwidth]{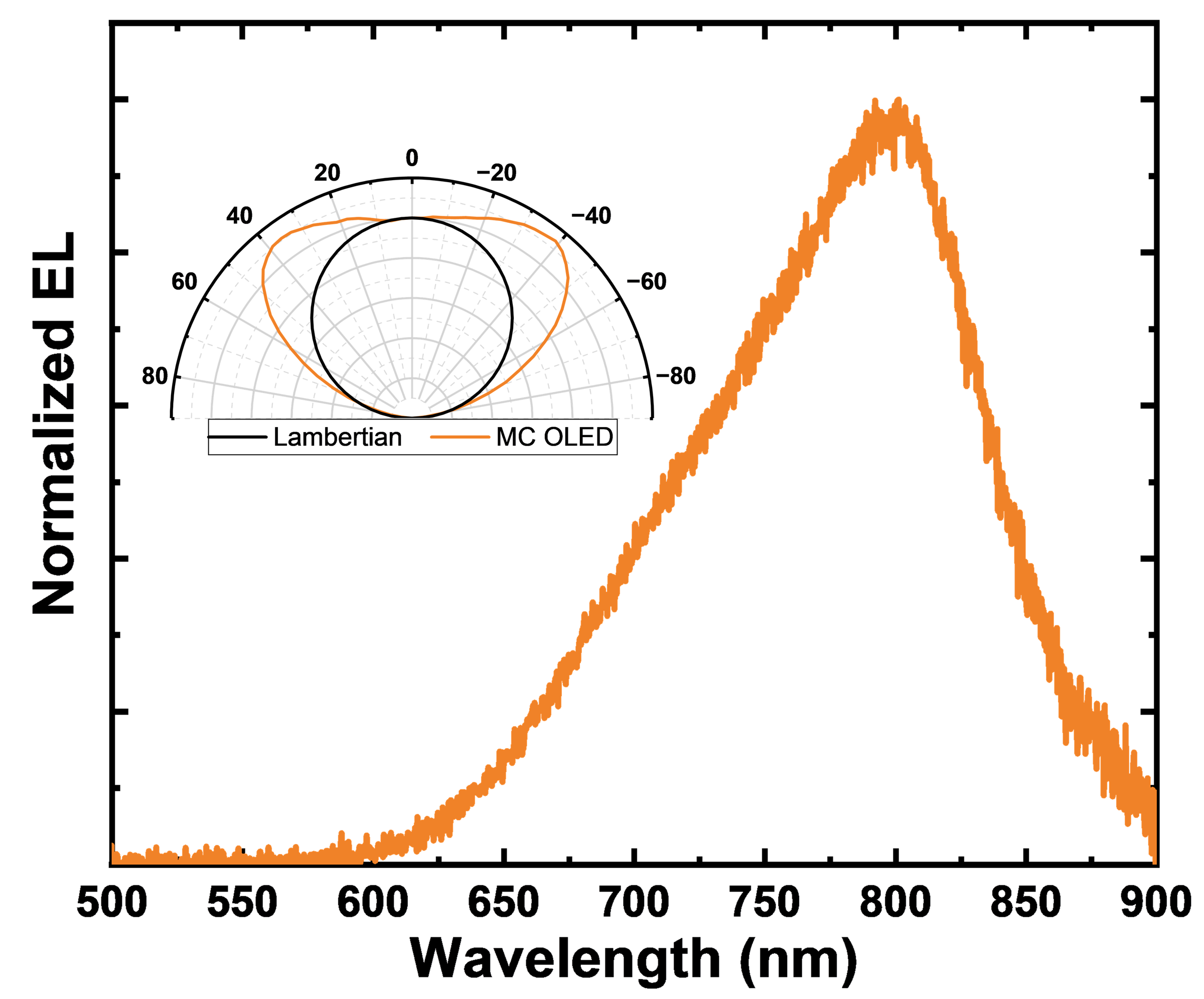}
\caption{
Electroluminescence (EL) characteristics of the weak-coupling microcavity OLED. Normalized EL spectrum of the microcavity OLED. Inset: angular emission profile compared with an ideal Lambertian emitter.}
\label{S1}
\end{figure}

\begin{figure}[t!]
\centering
\includegraphics[width=0.6\textwidth]{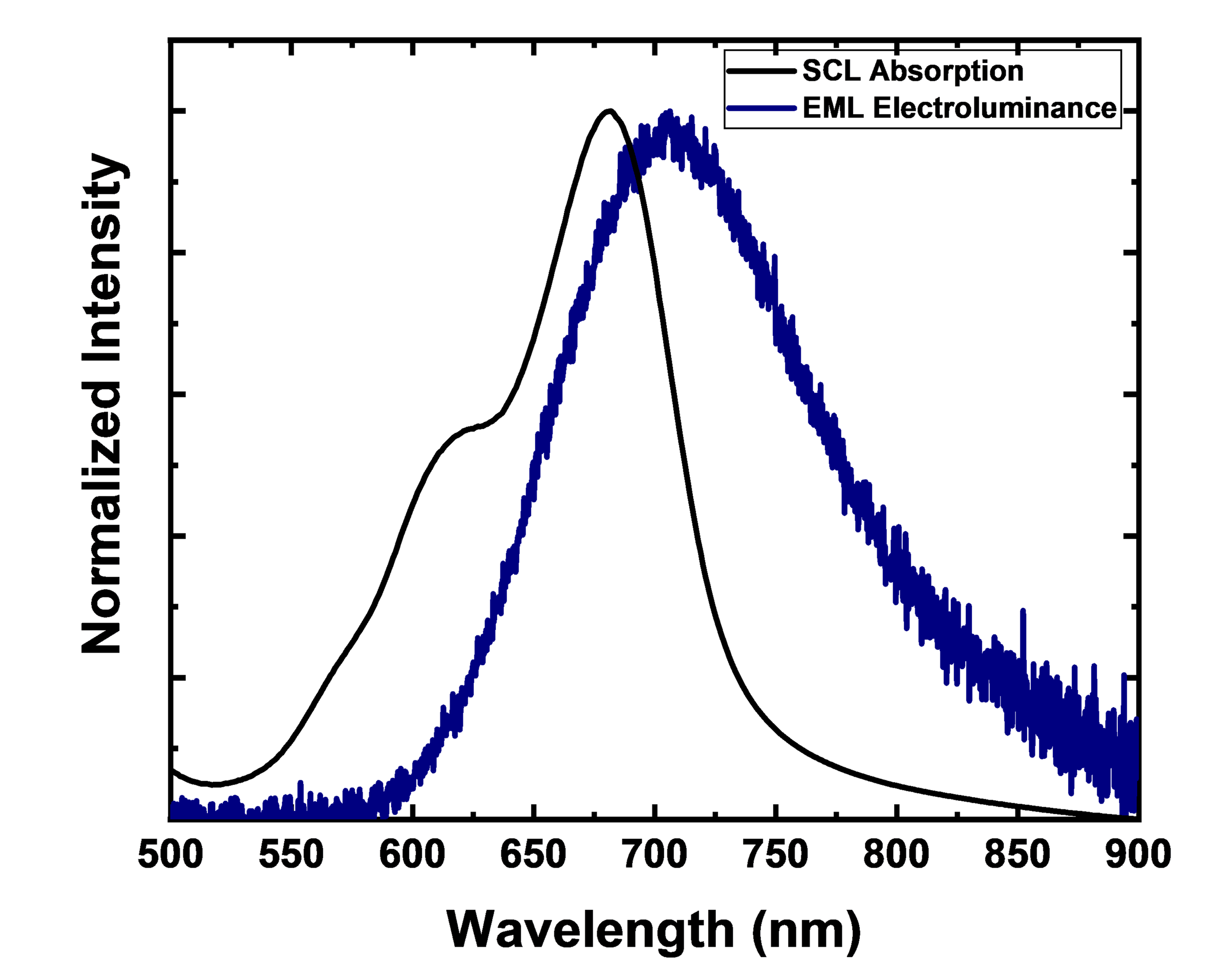}
\caption{
Spectral overlap between the emission layer (EML) and the strong-coupling layer (SCL). 
Normalized absorption spectrum of the SubNc-containing SCL (black) and normalized electroluminescence spectrum of the EML (blue).
}
\label{S2}
\end{figure}

\begin{figure}[t!]
\centering
\includegraphics[width=0.6\textwidth]{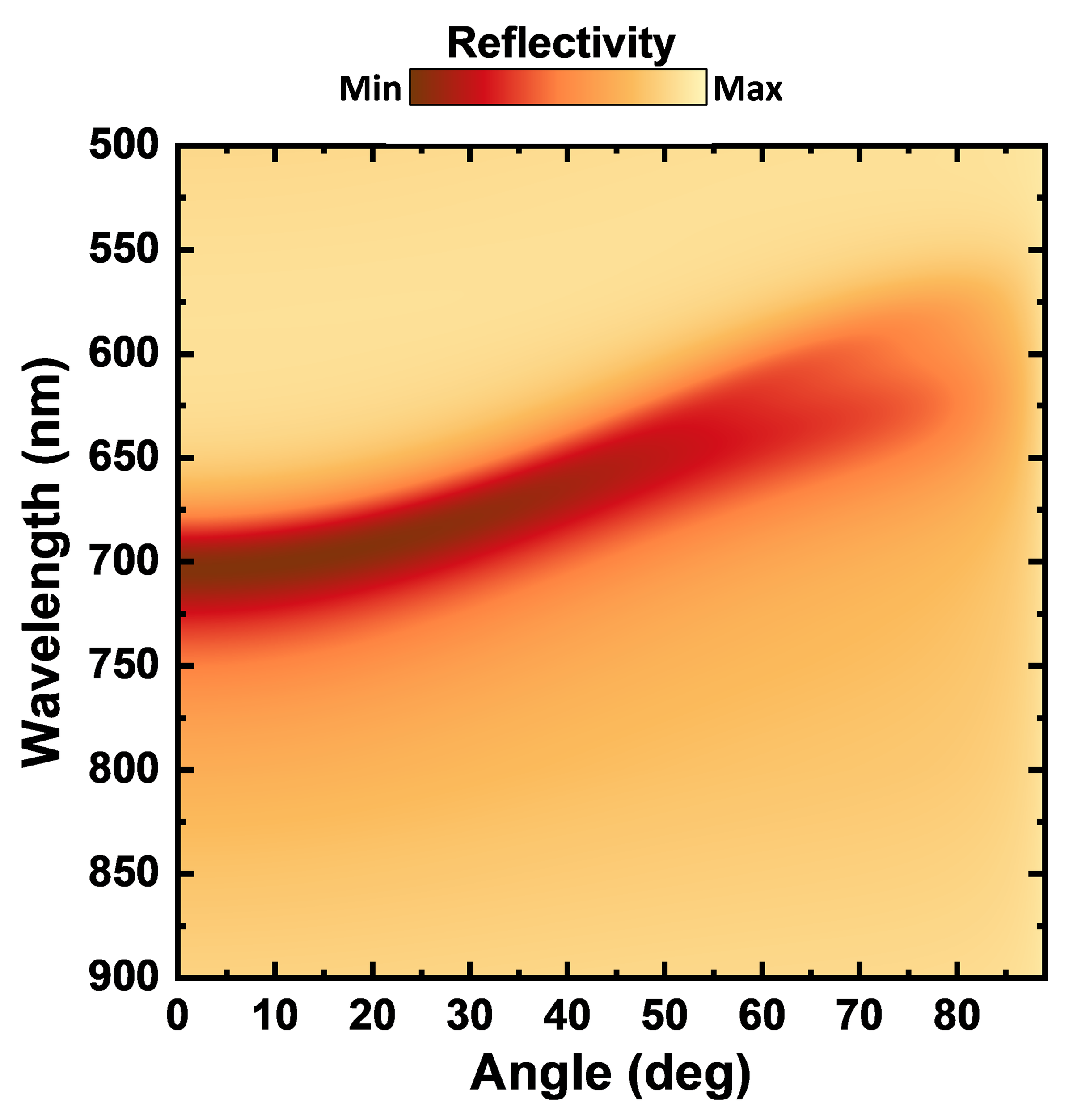}
\caption{
Transfer-matrix-method simulation of angle-resolved reflectivity of the microcavity OLED without SCL exciton contribution.
}
\label{CavTMM}
\end{figure}

\begin{figure}[t!]
\centering
\includegraphics[width=.8\textwidth]{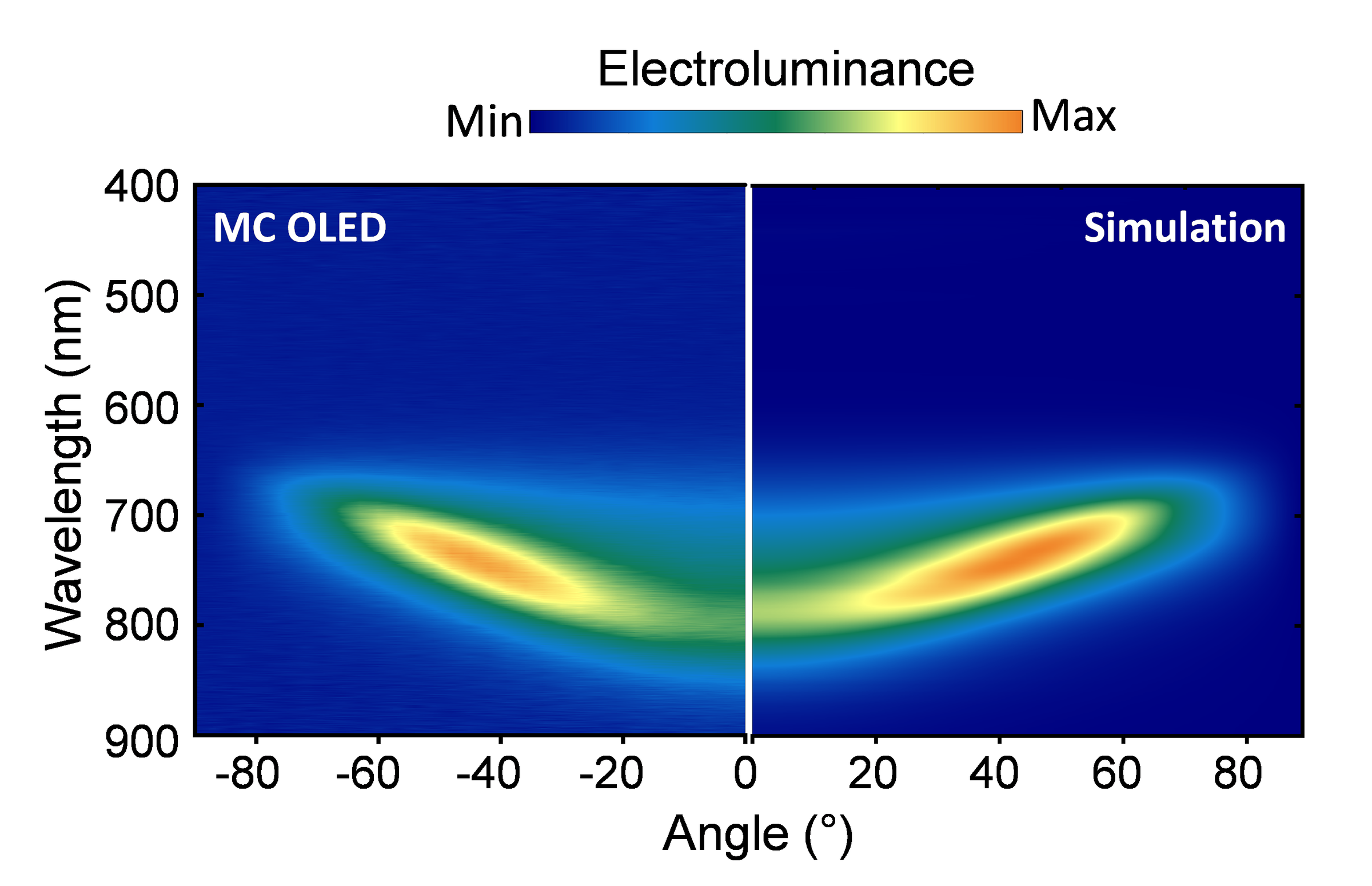}
\caption{
Angle-resolved electroluminescence of the microcavity OLED. 
Measured EL dispersion of the MC OLED (left) compared with the corresponding optical simulation (right).}
\label{S3}
\end{figure}

\begin{figure}[t!]
\centering
\includegraphics[width=.8\textwidth]{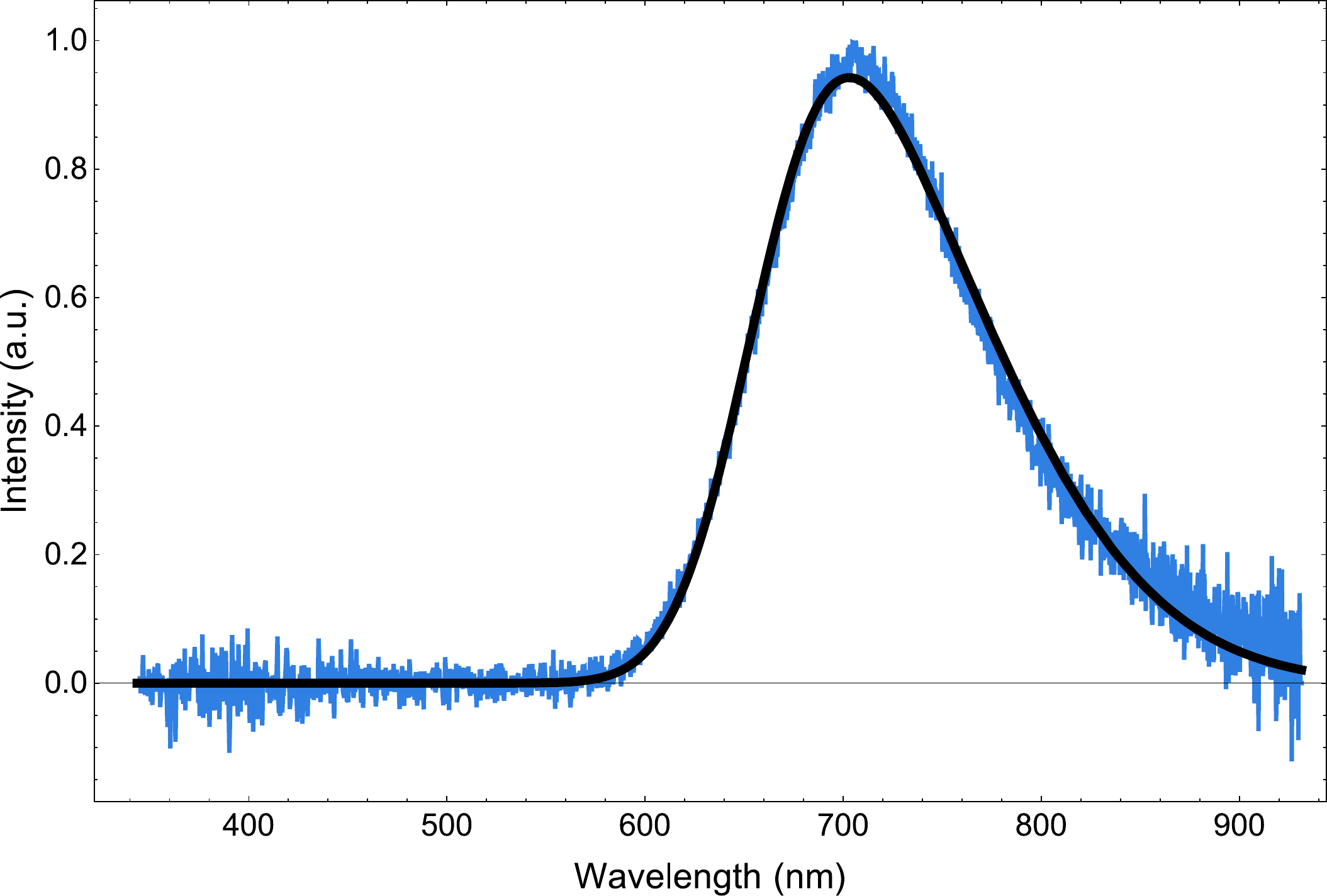}
\caption{Measured PL spectrum of DCN-SPTPA (blue) and the fitted function~\eqref{eq:fitted_PL} (black).}
\label{S4}
\end{figure}

\begin{figure}[t!]
\centering
\includegraphics[width=\textwidth]{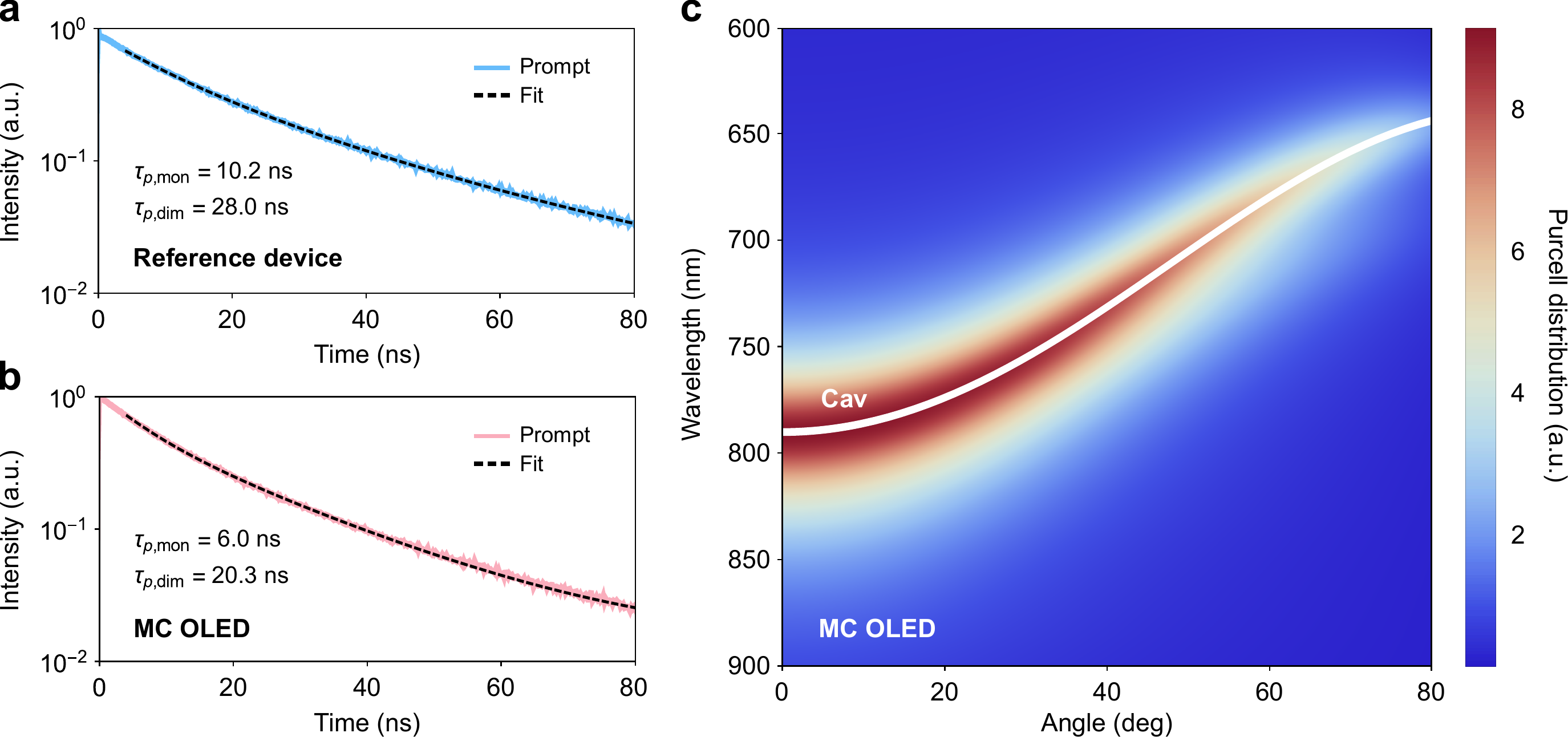}
\caption{TRPL measurement results, fittings, and theoretical Purcell distribution for reference device and MC OLED. (a) Prompt emission from the reference device. (b) Prompt emission from the MC OLED. (c) TMM-simulated, angle- and wavelength-dependent Purcell distribution for the MC OLED. The white solid line shows the uncoupled cavity mode. The slight difference in the prompt fluorescence lifetimes (7.8~ns for the reference device in the main text and 10.2~ns for the reference device presented here) arises from differences between fabrication batches and is consistent with the sensitivity of TADF excited-state dynamics to small variations in the emitter doping concentration within the host matrix.}
\label{S5}
\end{figure}

\begin{figure}[t!]
\centering
\includegraphics[width=.7\textwidth]{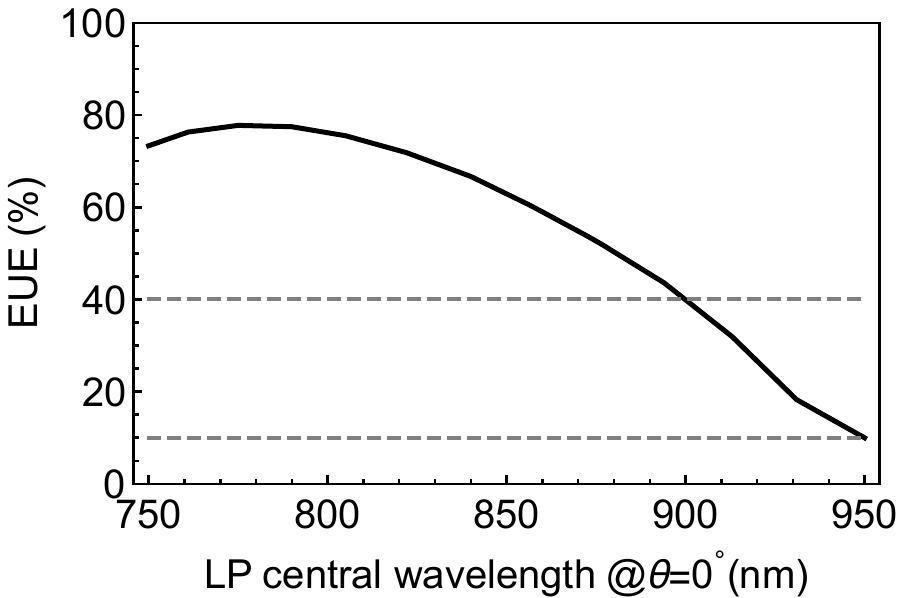}
\caption{Simulated exciton utilization efficiency (EUE) as a function LP central wavelength at normal incidence. The efficiency drops to one half of its maximum at 900 nm and to 10~\% at 950 nm.}
\label{S7}
\end{figure}

\textbf{Supplementary Table~\ref{tab:statistics}} 
Pixel-to-pixel EQE statistics for POLED-780 and POLED-815.\\
\textbf{Supplementary Table~\ref{tab:literature_eqe}} 
Comparison of POLED-780 and POLED-815 with reported TADF-based NIR OLEDs.\\
\textbf{Supplementary Table~\ref{tab:phosphorescent_literature_eqe}} 
Comparison of POLED-780 and POLED-815 with reported phosphorescent NIR OLEDs.\\
\textbf{Supplementary Figure~\ref{S1}} 
Electroluminescence spectrum and angular emission profile of the weak-coupling microcavity OLED.\\
\textbf{Supplementary Figure~\ref{S2}} 
Spectral overlap between the emissive layer and the strong-coupling layer.\\
\textbf{Supplementary Figure~\ref{CavTMM}} 
TMM-simulated angle-resolved reflectivity of the weak-coupling microcavity OLED.\\
\textbf{Supplementary Figure~\ref{S3}} 
Measured and simulated angle-resolved electroluminescence of the weak-coupling microcavity OLED.\\
\textbf{Supplementary Figure~\ref{S4}} 
Photoluminescence spectrum of DCN--SPTPA and fitted emission profile used in the rate-equation model.\\
\textbf{Supplementary Figure~\ref{S5}} 
Prompt TRPL dynamics and calculated Purcell factors for the weak-coupling microcavity OLED.\\
\textbf{Supplementary Figure~\ref{S7}} 
Simulated exciton utilization efficiency at longer wavelengths.\\
\textbf{Supplementary Note~\ref{Lambertian_calc}} 
Calculation of the Lambertian overlap.\\
\textbf{Supplementary Note~\ref{rate_equation}} 
Rate-equation model for the TRPL dynamics.\\
\textbf{Supplementary Note~\ref{pumping}} 
Radiative pumping into the lower polariton mode.\\
\textbf{Supplementary Note~\ref{EUE}} 
Exciton utilization efficiency.\\

\newpage

\begin{table}[h]
\centering
\caption{Pixel-to-pixel EQE statistics for POLED-780 and POLED-815. Peak EQE values were extracted from nominally identical pixels fabricated on the same device substrates.}
\label{tab:statistics}
\begin{tabular}{lcc}
\hline
 & \textbf{POLED-780} & \textbf{POLED-815} \\
\hline
\textbf{Pixel 1} & 12.69\% & 9.75\% \\
\textbf{Pixel 2} & 11.90\% & 8.15\% \\
\textbf{Pixel 3} & 10.07\% & 8.96\% \\
\textbf{Pixel 4} & 9.01\% & 8.63\% \\
\textbf{Pixel 5} & 8.08\% & 8.84\% \\
\textbf{Pixel 6} & 10.64\% & 10.88\% \\
\textbf{Pixel 7} & 11.41\% & 10.37\% \\
\textbf{Pixel 8} & -- & 9.13\% \\
\hline
\end{tabular}
\end{table}

\begin{table}[htbp]
\centering
\caption{Comparison of POLED-780 and POLED-815 with reported TADF-based NIR OLEDs emitting between 750 and 850~nm. Peak emission wavelength and maximum reported EQE are listed for each device.}
\label{tab:literature_eqe}
\begin{tabular}{lccc}
\toprule
\textbf{Name} & \textbf{Peak wavelength (nm)} & \textbf{EQE (\%)} & \textbf{Reference} \\
\midrule
POLED-780 & 780 & 12.7 & \textcolor{red}{This work} \\
POLED-815 & 815 & 10.9 &  \textcolor{red}{This work} \\
Py-TPA & 761 & 13.20 & \cite{Tai2023_CEJ_139534} \\
APDC-DTPA & 777 & 2.19 & \cite{Yuan2017_AFMinfrared} \\
DCPA-TPA (30 wt\% : CBP) & 752 & 1.40 & \cite{Yu2020_Angew} \\
DCPA-TPA (non-doped) & 838 & 0.58 & \cite{Yu2020_Angew} \\
DCPA-BBPA (20 wt\% : CBP) & 774 & 1.30 & \cite{Yu2020_Angew} \\
DCPA-BBPA (30 wt\% : CBP) & 812 & 0.50 & \cite{Yu2020_Angew} \\
TCN-TPA & 841 & 1.10 & \cite{Liang2023_JMCC} \\
AQTC-DTPA (30 wt\%) & 754 & 2.50 & \cite{Cheng2022_CEJ_132744} \\
AQTC-DTPA (40 wt\%) & 770 & 1.51 & \cite{Cheng2022_CEJ_132744}  \\
AQTC-DTPA (50 wt\%) & 788 & 0.76 & \cite{Cheng2022_CEJ_132744}  \\
AQTC-DTPA (60 wt\%) & 810 & 0.51 & \cite{Cheng2022_CEJ_132744}  \\
AQTC-DTPA (70 wt\%) & 828 & 0.41 & \cite{Cheng2022_CEJ_132744}  \\
TPAAP (AP100) & 765 & 5.10 & \cite{Xue2019_AdvMater} \\
TPAM-BF$_2$ (10 wt\%) & 750 & 5.90 & \cite{Shahalizad2021_AFM} \\
TPAM-BF$_2$ (15 wt\%) & 758 & 4.00 & \cite{Shahalizad2021_AFM} \\
TPAM-BF$_2$ (20 wt\%) & 759 & 3.90 & \cite{Shahalizad2021_AFM} \\
TPAM-BF$_2$ (30 wt\%) & 765 & 2.30 & \cite{Shahalizad2021_AFM} \\
BDC-1 (20 wt\% BDC-2:CBP) & 750 & 1.44 & \cite{Kim2018_NatPhoton} \\
BDC-1 (40 wt\% BDC-2:CBP) & 761 & 0.71 & \cite{Kim2018_NatPhoton} \\
BDC-1 (60 wt\% BDC-2:CBP) & 771 & 0.34 & \cite{Kim2018_NatPhoton} \\
BDC-1 (non-doped) & 782 & 0.27 & \cite{Kim2018_NatPhoton} \\
BDC-2 (40 wt\% BDC-3:CBP) & 796 & 0.30 & \cite{Kim2018_NatPhoton} \\
dpTPAAP (30 wt\% : TPBi) & 752 & 6.80 & \cite{Xue2021_SciChinaChem} \\
dpTPAAZ (5 wt\% : TPBi) & 757 & 1.20 & \cite{Xue2021_SciChinaChem} \\
SDPA-ADPC (non-doped) & 782 & 2.55 & \cite{Liu2021_OrgEl} \\
TPAAP-D (non-doped) & 766 & 2.50 & \cite{Cheng2022_CEJ_132822} \\
CAT-TPE (pristine) & 755 & 0.20 & \cite{Congrave2022_JMCC} \\
TBSMCN & 804 & 2.20 & \cite{Yu2022_Angew_AIEgen} \\
DCN-SPTPA & 800 & 2.61 & \cite{Wang2023_AFM_DCNSPTPA} \\
\bottomrule
\end{tabular}
\end{table}

\newpage
\begin{table}[htbp]
\centering
\caption{Comparison of POLED-780 and POLED-815 with reported phosphorescent NIR OLEDs emitting between 750 and 850~nm. Peak emission wavelength and maximum reported EQE are listed for each device.}
\label{tab:phosphorescent_literature_eqe}
\small
\begin{tabular}{lccc}
\toprule
\textbf{Name} & \textbf{Peak wavelength (nm)} & \textbf{EQE (\%)} & \textbf{Reference} \\
\midrule
POLED-780 & 780 & 12.7 & \textcolor{red}{This work} \\
POLED-815 & 815 & 10.9 &  \textcolor{red}{This work} \\
Pt-1 & 773 & 9.10 & \cite{Graham2011PtPorphyrins} \\
Pt-13 & 754 & 7.51 & \cite{Wang2020PtPhosphors800nm} \\
Pt-14 & 794 & 10.61 & \cite{Wang2020PtPhosphors800nm} \\
Pt-15 & 758 & 9.65 & \cite{Wang2020PtPhosphors800nm} \\
Pt-16 & 803 & 9.58 & \cite{Wang2020PtPhosphors800nm} \\
Pt-20 & 790 & 0.90 & \cite{Pander2022ExcimerAggregatePt} \\
Pt-23 & 820 & 1.20 & \cite{Pander2022ExcimerAggregatePt} \\
Pt-31 & 760 & 2.73 & \cite{Yu2023ButterflyPt} \\
Ir-1 & 765 & 4.50 & \cite{Xue2017HomolepticIr} \\
Ir-2 & 824 & 0.50 & \cite{Xue2017HomolepticIr} \\
Ir-5 & 760 & 1.50 & \cite{You2020SigmaPiIr} \\
Ir-12 & 784 & 5.42 & \cite{Chang2023LongWavelengthIr} \\
Os-2 & 814 & 1.50 & \cite{Lee2009OsmiumNIR} \\
Os-5 & 776 & 3.10 & \cite{Peng2022OsDeuteration} \\
Os-5-d & 776 & 3.77 & \cite{Peng2022OsDeuteration} \\
Os-5-d / CBP-d host & 776 & 3.96 & \cite{Peng2022OsDeuteration} \\
Os-6 & 794 & 2.94 & \cite{Peng2022OsDeuteration} \\
Os-7 & 811 & 0.97 & \cite{Zhu2022Os811nm} \\
\bottomrule
\end{tabular}
\end{table}

\FloatBarrier

\clearpage

\suppnote{Lambertian overlap}{Lambertian_calc}

To quantify the angular stability, we compared the measured angle-dependent radiant intensity, integrated over the full electroluminescence spectrum, with an ideal Lambertian profile, $I(\theta)=I_0\cos\theta$. The polariton OLEDs retain emission beyond 60$^\circ$ and show Lambertian overlaps of 99.52\% and 99.88\% for POLED-780 and POLED-815, respectively (Fig.~\ref{Fig1}), confirming that the polariton emission remains close to the non-cavity OLED reference despite its photonic character.
The Lambertian overlap was calculated from the normalized angle-dependent emission intensity as
\begin{equation}
\mathcal{O}_\mathrm{Lam}
=
\frac{
\int_{\theta_\mathrm{min}}^{\theta_\mathrm{max}}
I_\mathrm{meas}(\theta) I_\mathrm{Lam}(\theta)\, d\theta
}{
\sqrt{
\int_{\theta_\mathrm{min}}^{\theta_\mathrm{max}}
I_\mathrm{meas}^2(\theta)\, d\theta
\int_{\theta_\mathrm{min}}^{\theta_\mathrm{max}}
I_\mathrm{Lam}^2(\theta)\, d\theta
}},
\end{equation}
where $I_\mathrm{Lam}(\theta)=\cos\theta$ and both profiles are normalized to unity at $\theta=0^\circ$.

\suppnote{Rate-equation model}{rate_equation}

Here we present a rate-equation model capable of reproducing the fitted lifetimes. Both the monomers and dimers radiatively pump the SCL, both in a prompt and delayed fashion due to DCN-SPTPA being a TADF material. Once populated, SCL depopulates faster than we can experimentally resolve. We pump both devices with low enough powers for bimolecular annihilation processes to be omitted. Thus, Eq.~\eqref{eq:TRPL_model} can be viewed as the solution of the following system of coupled rate equations.
\begin{align}
    \frac{dS_j(t)}{dt}&\approx k_\text{RISC,\textit{j}}T_j(t)-(k_{r,j}^\text{tot}+k_\text{ISC,\textit{j}})S_j(t),\hspace{5pt}j=\text{mon, dim},
    \label{eq:S_eml}\\
    \frac{dT_j(t)}{dt}&\approx k_\text{ISC,\textit{j}}S_j(t)-k_\text{RISC,\textit{j}}T_j(t),\hspace{5pt}j=\text{mon, dim},
    \label{eq:T_eml}\\
    \frac{dM(\lambda,t)}{dt}&\approx k_{r,\text{mon}}(\lambda)S_\text{mon}(t)+k_{r,\text{dim}}(\lambda)S_\text{dim}(t)-\kappa(\lambda)M(\lambda,t).
    \label{eq:Mode}
\end{align}
Here, the external pump has been switched off and $S_j$ and $T_j$ are, respectively, the DCN-SPTPA singlet and triplet densities (monomers or dimers), connected by ISC and RISC. The singlets emit with the Purcell-enhanced total rate of $k_{r,j}^\text{tot}$. Nonradiative losses are approximated as negligible. $M(\lambda,t)$ is the mode of interest, i.e., cavity mode in the weak-coupling regime/middle or lower polariton in the strong-coupling regime, and it gets depopulated with the rate $\kappa(\lambda)$.

Note that the rate of radiative pumping is modified solely due to the Purcell effect (see Supplementary Note~\ref{pumping}). It also dominates over the vibrational pumping of lower polariton, which can thus be neglected.

With large enough $\kappa(\lambda)$, the mode $M(\lambda,t)$ gets ``immediately" depopulated and it can therefore be adiabatically eliminated. That is,
\begin{equation}
\begin{split}
    \frac{dM(\lambda,t)}{dt}&\approx0\\
    \Leftrightarrow\kappa(\lambda)M(\lambda,t)&\approx k_{r,\text{mon}}(\lambda)S_\text{mon}(t)+k_{r,\text{dim}}(\lambda)S_\text{dim}(t).
\end{split}
\end{equation}
Since $I(\lambda,t)\propto\kappa(\lambda)M(\lambda,t)$, we can see how Eq.~\eqref{eq:TRPL_model} indeed gives the TRPL intensity, with
\begin{align}
\tau_{p,j} &= \frac{2}{k_{r,j}^\text{tot}+k_\text{ISC,\textit{j}}+k_\text{RISC,\textit{j}} + \sqrt{(k_{r,j}^\text{tot}+k_\text{ISC,\textit{j}}+k_\text{RISC,\textit{j}})^2 - 4\,k_{r,j}^\text{tot}k_\text{RISC,\textit{j}}}},
\label{eq:prompt_lifetime}
\\
\tau_{d,j} &= \frac{2}{k_{r,j}^\text{tot}+k_\text{ISC,\textit{j}}+k_\text{RISC,\textit{j}} - \sqrt{(k_{r,j}^\text{tot}+k_\text{ISC,\textit{j}}+k_\text{RISC,\textit{j}})^2 - 4\,k_{r,j}^\text{tot}k_\text{RISC,\textit{j}}}}.
\end{align}

The radiative rate can be written as
\begin{equation}
    k_{r,j}^\text{tot}=k_{0,j}\int d\lambda F_{P,j}(\lambda)\mathcal{S}_j(\lambda),
    \label{eq:rad_rate}
\end{equation}
where $F_{P,j}(\lambda)$ is the angle-averaged Purcell distribution and $\mathcal{S}_j(\lambda)$ is the normalized PL spectrum of the bare emitter. For monomers, we take $k_{0,\text{mon}}=3.8\times10^7\text{ s}^{-1}$~\cite{Wang2023_AFM_DCNSPTPA}. In addition, $k_\text{ISC,mon}=4.5\times10^7\text{ s}^{-1}$ and $k_\text{RISC,mon}=12.7\times10^3\text{ s}^{-1}$. The PL spectrum is obtained by fitting a skewed Gaussian into the measurement data, which in our case yields (see Supplementary Fig.~\ref{S4})
\begin{equation}
    \mathcal{S}_\text{mon}(\lambda)=0.58\exp\Bigg[-\frac{(\lambda/\text{nm}-656.28)^2}{18834.90}\Bigg]\Big\{1 + \text{erf}\big[0.02(\lambda/\text{nm} - 656.28)\big]\Big\}
    \label{eq:fitted_PL}
\end{equation}
up to a normalization factor. Finally, having established that the Purcell factor in the strong-coupling case follows exactly the same formalism as in the weak-coupling case (see Supplementary Note~\ref{pumping}), we may solve it numerically using the classical transfer matrix method. The resulting Purcell distribution, $F_{P,\text{mon}}(\lambda,k_\Vert)=P_\text{POLED}(\lambda,k_\Vert)/P_\text{vacuum}(\lambda,k_\Vert)$, is shown in Fig.~\ref{Fig4}c for POLED-780. Here, $P$ is the emitted power, and the in-plane momentum $k_\Vert$ is related to the outcoupling angle $\theta$ via $k_\Vert=\frac{2\pi}{\lambda}\sin\theta$. The corresponding Purcell distribution for the MC OLED is shown in Supplementary Fig.~\ref{S5}c.

Substituting the fitted spectrum and numerically evaluated Purcell distribution first to Eq.~\eqref{eq:rad_rate} and then to Eq.~\eqref{eq:prompt_lifetime}, we get $\tau_{p,\text{mon}}=7.6$~ns for the reference device and $\tau_{p,\text{mon}}=6.2$~ns for POLED-780. In the weak-coupling case, we get $\tau_{p,\text{mon}}=10.1$~ns for the reference device and $\tau_{p,\text{mon}}=5.6$~ns for the MC OLED. All the values are in excellent agreement with the experimental values.

\suppnote{Radiative pumping}{pumping}

The LP gets populated mainly by radiative pumping, i.e., incoherent emission from the EML. Assuming weak enough coupling between the EML emitters and the cavity mode, we can estimate this pumping rate with Fermi's golden rule (FGR),
\begin{equation}
\Gamma_{i\to f}=\frac{2\pi}{\hbar}\vert\langle f\vert H_I\vert i\rangle\vert^2\rho_{if}.
\label{eq:FGR}
\end{equation}
Here, $\hbar$ is the reduced Planck's constant, $\vert i\rangle$ and $\vert f\rangle$ are the initial and final eigenstates of the transition induced by $H_I$---the interaction Hamiltonian---and $\rho_{if}$ is their joint density of states.

The initial states $\vert i\rangle$ in our case are simply $\vert S_n\rangle$, i.e., singlet excitons living in the EML, and the final state $\vert f\rangle$ is
\begin{equation}
    \vert P_-\rangle=\frac{\alpha_-}{\sqrt{N}}\sum_{n=1}^N\vert S_n^{(2)}\rangle\otimes\vert0\rangle+\frac{\beta_-}{\sqrt{N}}\sum_{n=1}^N\vert S_n^{(1)}\rangle\otimes\vert0\rangle+\gamma_-\vert\mathcal{G}\rangle\otimes\vert1\rangle.
\end{equation}
$S^{(i)}_n$ labels the two singlet resonances in SCL, with $E_{S^{(2)}}>E_{S^{(1)}}$, and $N$ is the number of strongly coupled molecules. $\vert\alpha_-\vert^2$ is the higher-energy excitonic content of LP. Similarly, $\vert\beta_-\vert^2$ and $\vert\gamma_-\vert^2$ are the lower-energy excitonic and photonic contents. Finally, the relevant part of $H_I$ is
\begin{equation}
g\sum_n\vert\mathcal{G}\rangle\langle S_n\vert\hat{a}^\dagger+\text{h.c.},
\end{equation}
where $g$ is the (\textit{weak}) coupling strength between the EML singlets and cavity mode, and we sum over all the molecular sites in EML.

Substituting to FGR, we get
\begin{equation}
    \Gamma_{S_n\to P_-}=\frac{2\pi}{\hbar}\vert\gamma_-\vert^2\vert g\vert^2\rho_{if}.
\end{equation}
Considering Lorentzian broadening of the density of states~\cite{Garraway1996}, we can write
\begin{equation}
    \Gamma_{S_n\to P_-}\approx\frac{2\pi}{\hbar}\vert\gamma_-\vert^2\vert g\vert^2\frac{1}{\pi\hbar}\frac{\xi/2}{(\omega-\omega_-)^2+(\xi/2)^2},
    \label{eq:Lorentzian}
\end{equation}
where $\xi$ describes the LP's collective losses. Taking $\xi=\vert\alpha_-\vert^2\gamma_{\text{ex}_2}+\vert\beta_-\vert^2\gamma_{\text{ex}_1}+\vert\gamma_-\vert^2\gamma_\text{cav}$, we obtain
\begin{equation}
    \Gamma_{S_n\to P_-}=\frac{\vert\gamma_-\vert^2\vert g\vert^2}{\hbar^2}\frac{\vert\alpha_-\vert^2\gamma_{\text{ex}_2}+\vert\beta_-\vert^2\gamma_{\text{ex}_1}+\vert\gamma_-\vert^2\gamma_\text{cav}}{(\omega-\omega_-)^2+\frac{1}{4}(\vert\alpha_-\vert^2\gamma_{\text{ex}_2}+\vert\beta_-\vert^2\gamma_{\text{ex}_1}+\vert\gamma_-\vert^2\gamma_\text{cav})^2},
    \label{eq:rad-pump}
\end{equation}
from which we can see that the rate of radiative pumping decreases together with the LP's photonic content, i.e., $\lim_{\vert\gamma_-\vert^2\to0}\Gamma_{S_n\to P_-}=0$, consistently with Fig.~\ref{Fig4}c.

In the bad-cavity limit, where $\xi\approx\vert\gamma_-\vert^2\gamma_\text{cav}=\vert\gamma_-\vert^2\omega_-/Q$, we get
\begin{equation}
    \Gamma_{S_n\to P_-}(\omega_-)\approx\frac{2\mu^2Q}{\epsilon_0\hbar V_m},
    \label{eq:normal_Purcell}
\end{equation}
which coincides exactly with the rate of Purcell-enhanced emission to free space. The physical interpretation is that, in the low-Q limit, the EML singlets interact with the LP as if the latter was a mere cavity mode.
In Eq.~\eqref{eq:normal_Purcell}, we used the standard relation $g(\omega)=\mu\sqrt{\frac{\omega}{2\epsilon_0V_m}}$, where $\mu$ is the transition dipole moment of the EML singlets' emission, $\epsilon_0$ the vacuum permittivity, and $V_m$ the mode volume.

\suppnote{Exciton utilization efficiency}{EUE}

Under steady-state conditions, the exciton utilization efficiency (EUE) is given by
\begin{equation}
    \eta_\text{EUE}=\frac{k_{r.p.}}{k_r+k_{nr}},
    \label{eq:eue}
\end{equation}
where $k_{r.p.}$ is the rate of radiative pumping, $k_r$ is the total radiative rate of EML singlets, and $k_{nr}$ is the nonradiative rate. Restricting to prompt monomer emission and normal incidence, we get $k_r=k_{0,\text{mon}}\int d\lambda F_{P,\text{mon}}(\lambda,0)\mathcal{S}(\lambda)$ [cf. Eq.~\eqref{eq:rad_rate}]. Note that only photons that spectrally overlap with the LP contribute to radiative pumping. We determine this spectral region by fitting a two-peak distribution (Gaussian + Lorentzian) to $F_{P,\text{mon}}(\lambda,0)\mathcal{S}(\lambda)$ and integrating over the Lorentzian component. We estimate the nonradiative decay rate using an Ohmic spectral density (see Ref.~\cite{Siltanen2026}),
\begin{equation}
    k_{nr}=\omega e^{-\alpha\hbar\omega}\Big(1-e^{-\frac{\hbar\omega}{k_BT}}\Big)^{-1}.
\end{equation}
We use the cut-off parameter $\alpha=12.06$ and assume room temperature, corresponding to the envelope function in Fig.~\ref{Fig1}b.

By running the same TMM simulations as in Fig.~\ref{Fig4}c for multiple SCL thicknesses, performing the aforedescribed fits for each simulation, and substituting the resulting rates into Eq.~\eqref{eq:eue}, we get Fig.~\ref{S7}. Importantly, Fig.~\ref{S7} provides an upper bound on the actual EUE, as dimers, delayed emission, and emission at other angles are omitted. Nevertheless, the EQE can reasonably be expected to follow a similar trend.

\end{document}